\documentclass[reprint,amsmath,amssymb,superscriptaddress,showpacs,prb]{revtex4-2}
\usepackage{kotex}
\usepackage{graphicx}
\usepackage{color}
\usepackage[normalem]{ulem}
\usepackage{amsmath}
\usepackage{mathtools}
\usepackage{natbib}
\usepackage{hyperref}
\usepackage{float}
\usepackage{multirow}
\usepackage{upgreek}
\usepackage{array}
\usepackage{xcolor}	
\usepackage{color, colortbl}
\usepackage{booktabs}
\hypersetup{
    colorlinks=true,
    linkcolor=blue,
    citecolor = blue,
    filecolor=magenta,      
    urlcolor=blue,
    pdfpagemode=FullScreen,
    }

\newcommand{\rom}[1]{\uppercase\expandafter{\romannumeral#1\relax}}

\begin{document}

\title{Decoherence-resilient distributed quantum sensing beyond the standard quantum limit}

\author{Dong-Hyun Kim}
\email{These authors contributed equally}	
\affiliation{Center for Quantum Technology, Korea Institute of Science and Technology (KIST), Seoul, 02792, Korea}
\affiliation{Department of Physics, Yonsei University, Seoul 03722, Korea}

\author{Ilhwan Kim}
\email{These authors contributed equally}	
\affiliation{Center for Quantum Technology, Korea Institute of Science and Technology (KIST), Seoul, 02792, Korea}
\affiliation{Department of Applied Physics, Kyung Hee University, Yongin, 17104, Korea}

\author{Yosep Kim}
\affiliation{Department of Physics, Korea University, Seoul 02841, Korea}

\author{Seongjin Hong}
\affiliation{Department of Physics, Yonsei University, Seoul 03722, Korea}

\author{Yong-Su Kim}
\affiliation{Center for Quantum Technology, Korea Institute of Science and Technology (KIST), Seoul, 02792, Korea}
\affiliation{Division of Quantum Information, KIST School, Korea University of Science and Technology, Seoul 02792, Korea}

\author{Kwang Jo Lee}
\affiliation{Department of Applied Physics, Kyung Hee University, Yongin, 17104, Korea}

\author{Changhyoup Lee}
\affiliation{Department of Physics, Hanyang University, Seoul 04763, Korea}

\author{Hyang-Tag Lim}
\email{hyangtag.lim@kist.re.kr}
\affiliation{Center for Quantum Technology, Korea Institute of Science and Technology (KIST), Seoul, 02792, Korea}
\affiliation{Division of Quantum Information, KIST School, Korea University of Science and Technology, Seoul 02792, Korea}

\date{\today}

\begin{abstract}
Distributed quantum sensing exploits entangled states to estimate global functions of physical quantities with enhanced sensitivity beyond the standard quantum limit (SQL). In practice, however, unavoidable decoherence degrades quantum coherence and can lead to sensitivities lower than those of classical strategies. Here, we propose and experimentally demonstrate a noise-robust distributed quantum sensing protocol that employs local unitary operations to maintain enhancement beyond the SQL under dephasing. Using a four-photon Greenberger--Horne--Zeilinger state with the local Hadamard operations, we estimate the average of four phases distributed across four nodes via 7 km of optical fiber in a dephasing environment and observe enhancements from $1.72\pm0.29$ dB to $3.01\pm0.17$ dB over the SQL. Our results establish a practical route to decoherence-resilient quantum sensor networks with currently available entangled resources.
\end{abstract}

\maketitle

Quantum mechanical resources such as superposition, squeezing, and entanglement underpin a wide range of quantum information technologies, including quantum computing, communication, and sensing~\cite{steane1998, jozsa2003,horodecki2009, erhard2020, scarani2009, caves1981}.  Among these, quantum sensing has emerged as a particularly promising avenue, enabling precision measurements beyond classical limits by exploiting nonclassical states of light and matter. Demonstrations of quantum-enhanced sensing have employed squeezed states~\cite{gessner2020, pooser2020, zhuang2020, hong2025}, Gaussian states~\cite{oh2022}, Fock states~\cite{deng2024}, $N00N$ states~\cite{humphreys2013, slussarenko2017, hong2021, hong2022, rehman2022, namkung2024, kim2025}, and polarization entangled states~\cite{liu2021, zhao2021, kim2024, liu2024}, with applications spanning force sensing~\cite{pooser2020}, gravitational-wave detection~\cite{caves1981}, and phase imaging~\cite{brida2010, defienne2019}. 

Many practically relevant estimation problems naturally arise in networked settings, motivating the development of distributed quantum sensing (DQS)~\cite{gessner2018}. By distributing entanglement across spatially separated nodes, DQS enables the estimation of global functions of unknown parameters with sensitivities surpassing the standard quantum limit (SQL)~\cite{proctor2018}. This capability underlies proposed applications ranging from magnetic-field sensing~\cite{bate2025} and clock synchronization~\cite{komar2014, malia2022} to searches for ultralight dark-matter fields~\cite{backes2021}. Under idealized conditions, polarization-entangled photonic states can in principle achieve Heisenberg scaling (HS), with a precision that scales as $1/N^2$ in the number of photons $N$~\cite{liu2021, zhao2021, kim2024, liu2024}.

In practice, however, the advantages of DQS are severely constrained by decoherence~\cite{zang2026}. Entangled states are intrinsically fragile and highly susceptible to environmental noise, which degrades quantum coherence and can reduce the achievable sensitivity below the SQL. Considerable effort has therefore been devoted to developing strategies to mitigate decoherence in quantum sensing, including dynamical decoupling~\cite{lang2015, louzon2025}, decoherence-free subspaces~\cite{hamann2022, bate2025}, quantum error correction~\cite{zhuang2020, rojkov2022}, and unitary control techniques~\cite{sekatski2017,  proietti2019, zhang2019, zhou2021, zhou2023, zhou2024}. While these approaches have been extensively studied in single-sensor or centralized settings, their application to distributed quantum sensing remains largely unexplored, posing a major obstacle to the realization of practical quantum sensor networks.

Here we address this challenge by proposing and experimentally demonstrating a noise-robust DQS protocol based solely on local unitary operations. Focusing on dephasing noise, we show that appropriate local control can preserve quantum-enhanced sensitivity for all degrees of decoherence. We first present a theoretical analysis of an $N$-photon Greenberger--Horne--Zeilinger (GHZ) state, comparing the achievable sensitivities with and without local unitary operations through the quantum Cram\'er-Rao bound (QCRB) and the Cram\'er-Rao bound (CRB) under dephasing. We then experimentally implement the protocol using a four-photon GHZ state~\cite{pan2001} distributed across four nodes connected by 7 km of optical fiber, and estimate the average of four unknown phases. Our results demonstrate that, whereas conventional GHZ-based DQS rapidly loses its advantage even under weak dephasing, the incorporation of local unitary operations sustains sensitivity beyond the SQL for arbitrary dephasing strength, and notably recovers SQL-limited performance even under full dephasing at all nodes. These findings establish a practical and scalable route toward decoherence-resilient distributed quantum sensing using currently available photonic entanglement resources.

\begin{figure}[t]
	\includegraphics[width=\columnwidth]{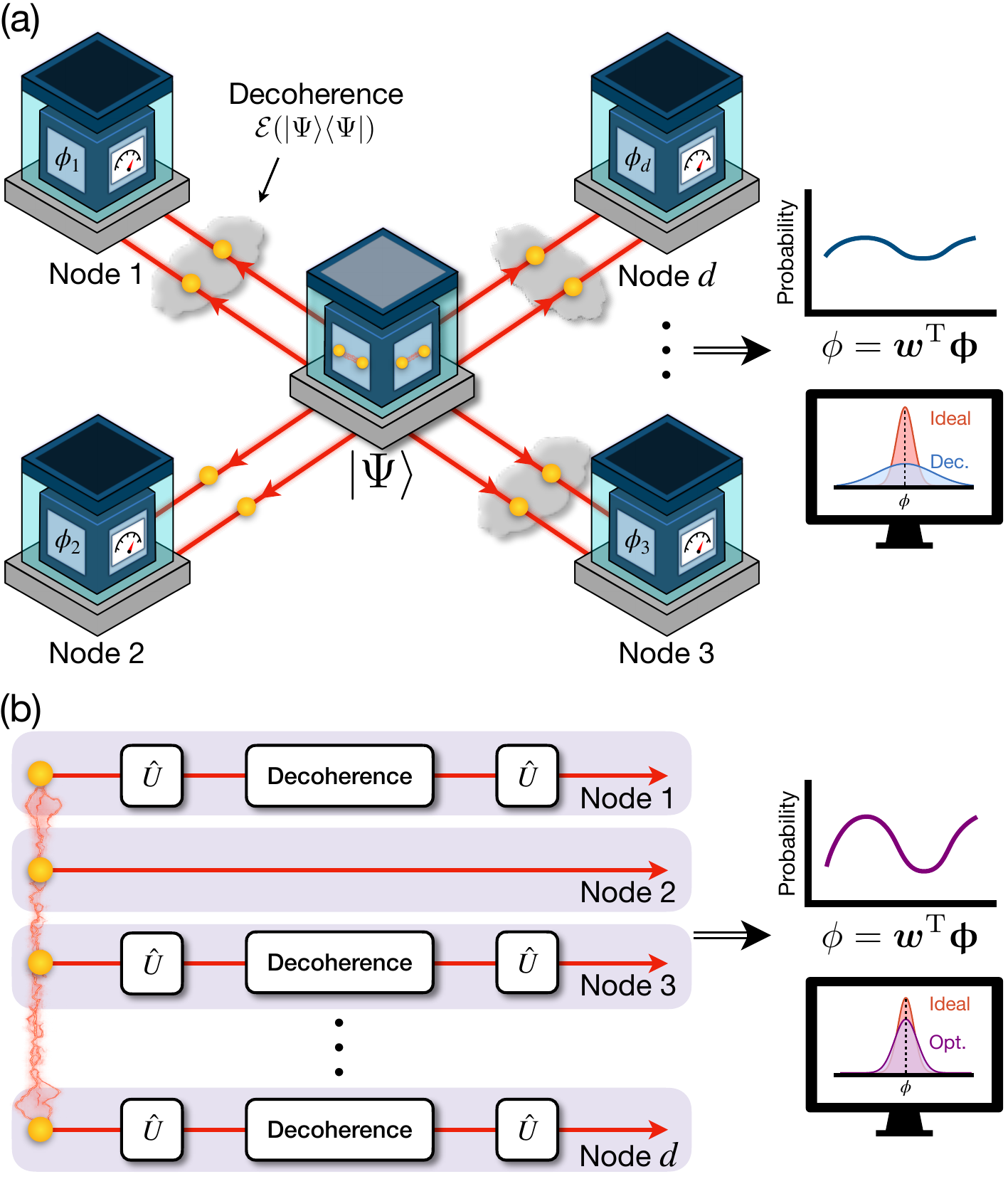}
	\caption{Schematic of distributed quantum sensing under decoherence and a decoherence-resilient protocol. (a) A probe state $|\Psi\rangle$ generated at a central node is distributed to multiple spatially separated nodes, where it is subject to decoherence. Each node locally encodes an unknown phase, $\boldsymbol{\upphi}=\{\phi_1,\phi_2,\dots,\phi_d\}$. The task of distributed quantum sensing is to estimate a global function, $\phi=\boldsymbol{w}^{T}\boldsymbol{\upphi}$, with sensitivity beyond the SQL. In conventional protocols, decoherence rapidly degrades entanglement, leading to the loss of quantum advantage. (b) In the proposed decoherence-resilient protocol, local unitary operations are applied before and after the decoherence process. This optimal strategy preserves quantum-enhanced sensitivity across all decoherence strengths and enables performance beyond the SQL.}
	\label{fig:figure1}
\end{figure}

\begin{figure*}[t]
	\includegraphics[width=\textwidth]{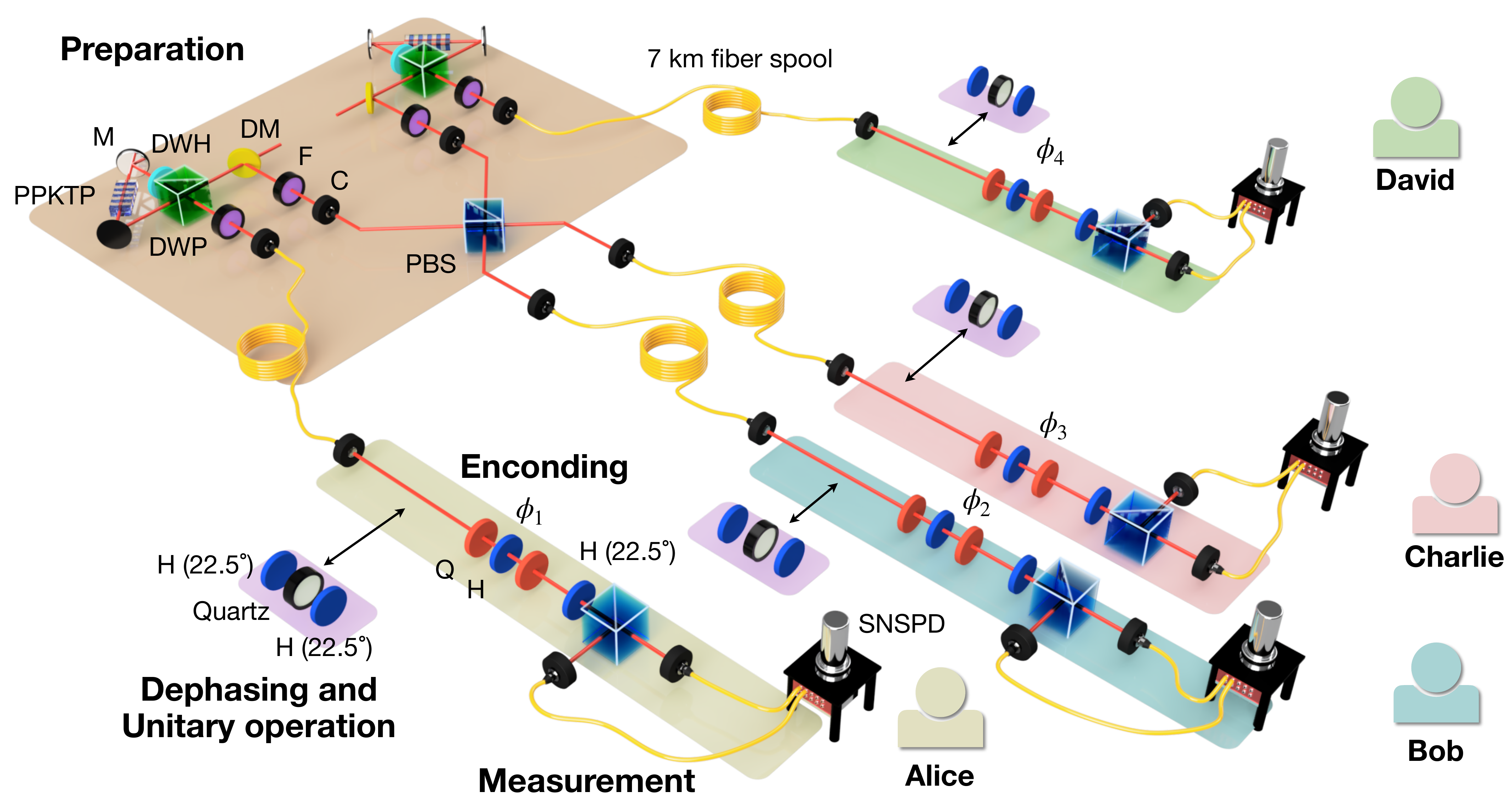} 
	\caption{Experimental setup for demonstrating dephasing-robust distributed quantum sensing. A four-photon entangled probe state $|\Psi\rangle_{\mathrm{GHZ}}^{4}$ is generated at a central node from two Bell states, each produced using a Sagnac interferometer configuration~\cite{pan2003}. The GHZ state is distributed to four spatially separated nodes via 7~km optical fiber spools, where local phase encoding is implemented using a combination of two quarter-wave plates (QWPs) and a half-wave plate (HWP). At each node, $\sigma_x$ measurements are performed using a HWP oriented at $22.5^\circ$ followed by a polarizing beam splitter (PBS), and fourfold coincidence events are recorded using superconducting nanowire single-photon detectors (SNSPDs). Controlled dephasing is introduced by inserting quartz plates at each node. To realize the dephasing-robust DQS protocol, local Hadamard operations, implemented by HWPs set at $22.5^\circ$, are applied both before and after the dephasing channels. PPKTP: periodically poled KTiOPO; M: mirror; DWH: dual-wavelength half-wave plate; DWP: dual-wavelength polarizing beam splitter;DM: dichroic mirror; F: filter; C: coupler; PBS: polarizing beam splitter; HWP: half-wave plate; QWP: quarter-wave plate.}
	\label{fig:figure2}
\end{figure*}

\begin{figure}[t]
	\includegraphics[width=\columnwidth]{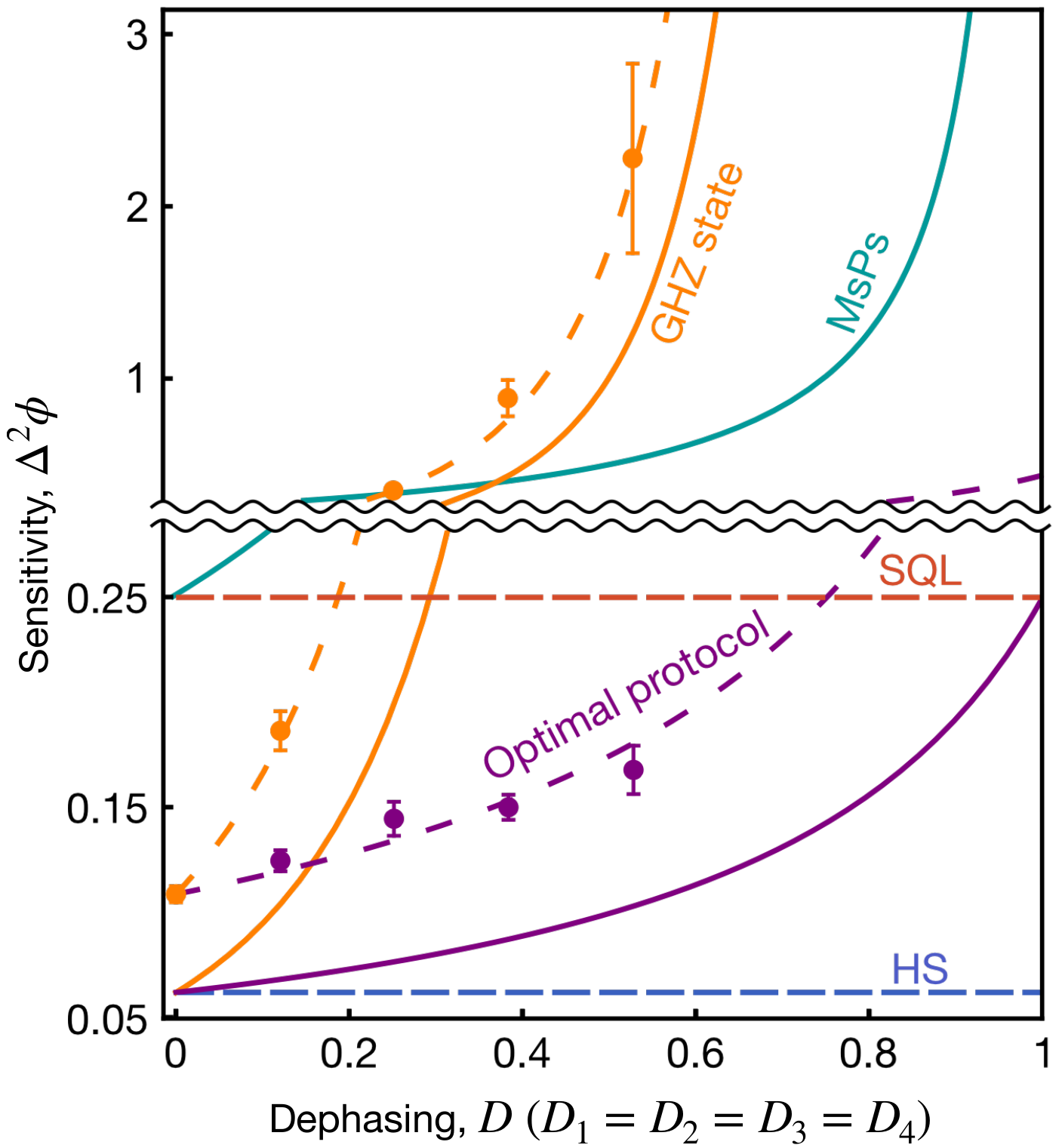} 
	\caption{Sensitivity degradation under dephasing noise. Sensitivity bounds and experimental results for distributed quantum sensing under varying dephasing strengths. Solid lines denote the QCRBs for the ideal probe states, while dashed lines indicate the corresponding CRBs evaluated under the experimental conditions. Results for the GHZ state and the optimal protocol are shown in orange and purple, respectively, with dots representing the experimentally measured sensitivities. Error bars indicate one standard deviation derived from the experimental data. The SQL and HS are shown as red and blue dashed lines, respectively. The cyan solid line represents the QCRB for mode- and particle-separable (MsPs) states.}
	\label{fig:figure3}
\end{figure}

\begin{figure*}[t]
	\includegraphics[width=\textwidth]{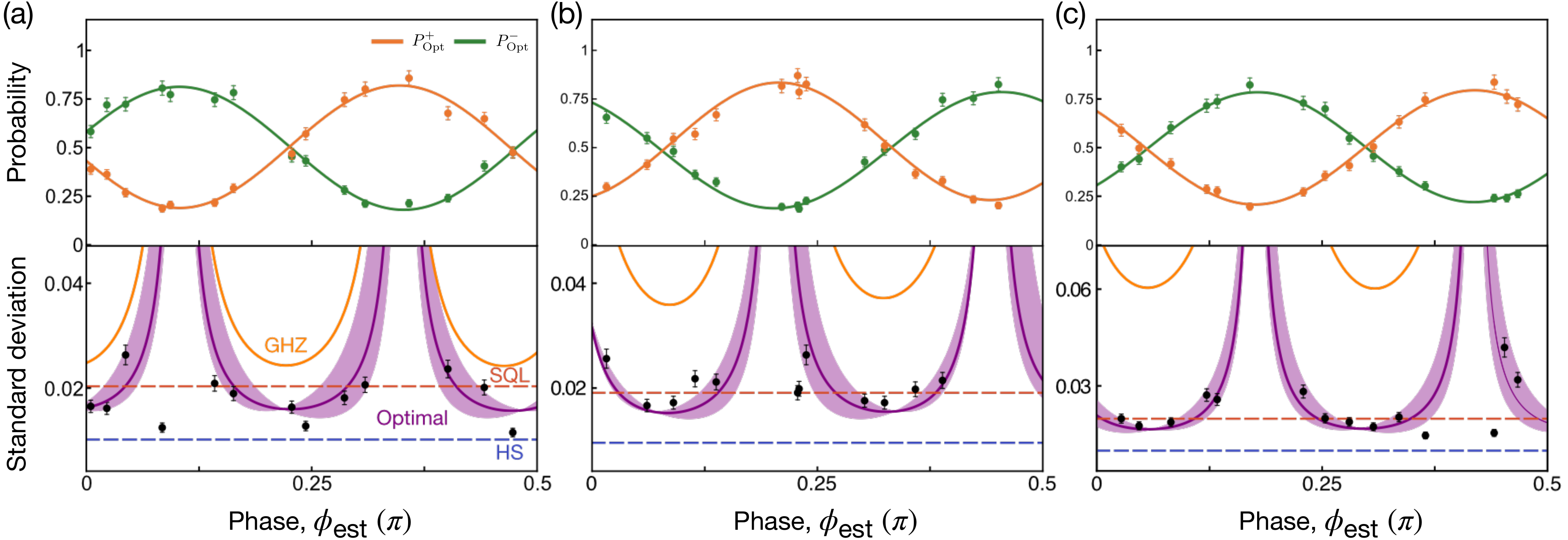} 
	\caption{Experimental phase estimation of the probe state using optimal protocol. (a)--(c), Experimentally measured average detection probabilities (upper panels) and the corresponding standard deviations of the estimated phase $\Delta \phi_{\mathrm{est}}$ (lower panels) obtained using the optimal protocol under strong dephasing. The data correspond to quartz plate lengths of (a), 6~mm, (b), 8~mm, and (c), 10~mm. The extracted visibilities of the optimal protocol are $(V^{+}_{\mathrm{opt}}, V^{-}_{\mathrm{opt}}) = \{(0.640 \pm 0.018, 0.628 \pm 0.018), (0.616 \pm 0.015, 0.569 \pm 0.014), (0.564 \pm 0.017, 0.587 \pm 0.019)\}$, respectively. In the lower panels, the orange solid line denotes the CRB for the GHZ state, while the purple solid line shows the CRB for the optimal protocol. The SQL and HS are indicated by the red and blue dashed lines, respectively. The purple shaded regions represent the 95\% confidence intervals derived from the uncertainties of the fitted parameters. Error bars for the probability data correspond to one standard deviation, and error bars for $\Delta \phi_{\mathrm{est}}$ are obtained using a bootstrap analysis with 100 resampled data sets~\cite{slussarenko2017,kim2025}.}
	\label{fig:figure4}
\end{figure*}

\subsection*{Results}
We consider a DQS scenario for estimating a global function of $d$ spatially distributed phases, $\phi = \bm{w}^{\mathrm{T}} \bm{\upphi}$, as illustrated in Fig.~\ref{fig:figure1}(a).  Here, the weight vector and the unknown phases are defined as $\bm{w} = (w_1, w_2, \dots, w_d)$, with $\sum_{j=1}^{d} |w_j| = 1$, and $\bm{\upphi} = (\phi_1, \phi_2, \dots, \phi_d)$, respectively. Each phase is imprinted locally onto a probe state $|\Psi\rangle$ via the unitary evolution $\hat{U}(\bm{\upphi}) = \exp(-i \boldsymbol{\hat{H}} \cdot \bm{\upphi})$, where $\boldsymbol{\hat{H}} = (\hat{H}_1, \dots, \hat{H}_d)$ denotes the local Hamiltonians~\cite{gessner2018}. The evolved state is therefore given by $\hat{U}(\bm{\upphi})|\Psi\rangle$.

An appropriate measurement described by a set of projectors $\{\hat{\Pi}_l\}$ yields a probability distribution $\{P_l\}$ for a given $\bm{\upphi}$. From these probabilities, an estimator $\phi_{\mathrm{est}}$ can be constructed using, for example, the maximum likelihood estimator (MLE)~\cite{kim2025, kim2024}. The sensitivity bound for estimating $\phi$, which characterizes the achievable quantum enhancement, is given by
\begin{equation}
	\Delta^2 \phi \geq \frac{\bm{w}^{\mathrm{T}} \bold{F}_{\mathrm{C}}^{-1} \bm{w}}{\mu}
	\geq \frac{\bm{w}^{\mathrm{T}} \bold{F}_{\mathrm{Q}}^{-1} \bm{w}}{\mu}.
	\label{eq:SB}
\end{equation}
These inequalities correspond to the CRB, defined in terms of the classical Fisher information matrix (CFIM) $\bold{F}_{\mathrm{C}}$, and the QCRB, expressed through the quantum Fisher information matrix (QFIM) $\bold{F}_{\mathrm{Q}}$~\cite{gessner2018}. Details of the CFIM and QFIM are provided in End Matter. For the theoretical analysis, the number of measurement repetitions is set to $\mu = 1$~\cite{gessner2018}.

We now analyze the effect of decoherence in the form of dephasing noise, as depicted in Fig.~\ref{fig:figure1}(a). The dephasing channel is described by the Kraus representation 
\begin{equation}
	\mathcal{E}(\rho) = \sum_j \hat{K}_j \rho \hat{K}_j^{\dagger},
	\label{eq:dep}
\end{equation}
where $\rho = |\Psi\rangle\langle\Psi|$ is the probe-state density matrix. For a single qubit, the Kraus operators are given by $\hat{K}_0 = \begin{pmatrix} 1 & 0 \\ 0 & \sqrt{1-D_j} \end{pmatrix}$ and $\hat{K}_1 = \begin{pmatrix} 0 & 0 \\ 0 & \sqrt{D_j} \end{pmatrix}$, where $0 \leq D_j \leq 1$ denotes the dephasing strength at the $j$th node~\cite{nielsen2011}.

As a representative probe, we consider an $N$-photon GHZ state, which achieves HS in the ideal case~\cite{gessner2018},
\begin{equation}
	|\Psi\rangle_{\mathrm{GHZ}}^{N}
	= \frac{1}{\sqrt{2}}
	\left( \bigotimes_{j=1}^{d} |H\rangle_j
	+ \bigotimes_{j=1}^{d} |V\rangle_j \right).
	\label{eq:ghz}
\end{equation}
After undergoing dephasing, the probe interacts with the phase evolution, resulting in the final state
$\hat{U}(\bm{\upphi}) \, \mathcal{E}(\rho_{\mathrm{GHZ}}) \, \hat{U}^{\dagger}(\bm{\upphi})$.
The state is measured in the $\sigma_x^{\otimes d}$ basis, yielding outcome probabilities~\cite{liu2021}
\begin{equation}
	P^{\pm}_{\mathrm{GHZ}}
	= \frac{1 \pm V_{\mathrm{GHZ}} \cos(N\phi)}{2},
	\label{eq:pro}
\end{equation}
where $V_{\mathrm{GHZ}} = \prod_{j=1}^{d} \sqrt{1-D_j}$ is the interference visibility,
corresponding to the off-diagonal coherence of the density matrix.

For $\bm{w} = (1,1,\dots,1)/d$, the sensitivity bound obtained from the QCRB and CRB is
\begin{equation}
	\Delta^2 \phi_{\mathrm{GHZ}}
	\geq \left( N^2 \prod_{j=1}^{d} (1-D_j) \right)^{-1}.
	\label{eq:FI}
\end{equation}
As detailed in End Matter and Supplementary Material Sec.~\rom{1}--A~\cite{Supple}, the CRB saturates the QCRB using local $\sigma_x^{\otimes d}$ measurements. Although HS is achieved in the absence of dephasing ($D_j = 0$), the sensitivity rapidly degrades with increasing dephasing, eventually leading to a complete loss of phase information.

To overcome this limitation, we introduce local unitary operations $\hat{U}$ that generate equal-superposition states, such as Hadamard gates, applied before and after the dephasing channels, as shown in Fig.~\ref{fig:figure1}(b). For a single-qubit input state $|H\rangle$ or $|V\rangle$, the unitary $\hat{U}$ always produces an equal superposition $\hat{U}|\Psi\rangle = \alpha |H\rangle + \beta |V\rangle$ with $|\alpha|^2 = |\beta|^2 = 1/2$. The resulting state with the optimal protocol is given by
\begin{equation}
	\rho_{\mathrm{opt}}
	= \sum_j
	\hat{U} \hat{K}_j \hat{U} \,
	\rho_{\mathrm{GHZ}} \,
	\hat{U}^{\dagger} \hat{K}_j^{\dagger} \hat{U}^{\dagger}.
	\label{eq:UFI}
\end{equation}
The local unitary operations effectively convert the fatal local $z$-axis dephasing noise into less destructive transverse noise, preventing the exponential reduction of coherence terms.
The optimality of this construction is confirmed by explicitly optimizing the unitary operations with respect to the QCRB, as shown in Supplementary Material Sec.~\rom{1}--B~\cite{Supple}.

After the phase evolution and $\sigma_x^{\otimes d}$ measurement, the sensitivity bound of the optimal protocol is obtained as
\begin{equation}
	\Delta^2 \phi_{\mathrm{opt}}
	\geq
	\left[ \left(\sum_{j=1}^{d}\sqrt{1-D_j}\right)^2 + \sum_{j=1}^{d}D_j \right]^{-1}.
	\label{eq:opt}
\end{equation}
Notably, as in the conventional DQS scheme, the CRB achieved by our local measurement saturates the corresponding QCRB.
Detailed calculations of the outcome probabilities and sensitivity bounds are provided in Supplementary Material Sec.~\rom{1}--B~\cite{Supple}. Remarkably, this result shows that local unitary operations not only preserve HS in the weak-dephasing regime, but also sustain quantum-enhanced sensitivity beyond the SQL of $1/N$ even as $D_j \to 1$, thereby enabling decoherence-resilient distributed quantum sensing.

We experimentally demonstrate the noise-robust distributed quantum sensing protocol for the case of $N=4$ photons distributed across $d=4$ nodes. The experimental setup is shown in Fig.~\ref{fig:figure2}. In the state preparation stage, a four-photon GHZ state, $|\Psi\rangle_{\mathrm{GHZ}}^{4} = (|HHHH\rangle + |VVVV\rangle)/\sqrt{2}$, is generated at a central wavelength of 1560~nm. The GHZ state is produced by interfering two photons at a polarization beam splitter (PBS), where the photons originate from two independent Bell states~\cite{pan2001}. These Bell states are prepared using type-II spontaneous parametric down-conversion (SPDC) in a Sagnac interferometer configuration. Further details of the GHZ-state generation are provided in End Matter.

The generated four-photon GHZ state is distributed from the central node to four remote nodes via 7~km optical fiber spools. Without subtracting accidental coincidences or multiphoton contributions, we observe a fourfold coincidence rate of $0.856 \pm 0.034$~Hz and a state fidelity of $F = \left( \mathrm{Tr}\sqrt{\sqrt{\rho_{\mathrm{GHZ}}}\rho_{\mathrm{exp}}\sqrt{\rho_{\mathrm{GHZ}}}} \right)^2= 0.787 \pm 0.011$.

At each node, the distributed state undergoes dephasing, implemented using a set of quartz plates, as illustrated in Fig.~\ref{fig:figure2}. Subsequently, four independent phase shifts, $\boldsymbol{\upphi} = \{\phi_1, \phi_2, \phi_3, \phi_4\}$, are locally encoded using a combination of two quarter-wave plates (QWPs) and one half-wave plate (HWP), resulting in the evolution $\hat{U}(\boldsymbol{\upphi}) \rho \hat{U}^{\dagger}(\boldsymbol{\upphi})$.

In the noise-robust protocol, the probe state $\rho_{\mathrm{opt}}$ is prepared by applying local Hadamard operations before and after the dephasing process. Experimentally, these local unitaries are implemented using HWPs oriented at $22.5^\circ$. Finally, fourfold coincidence measurements are performed using projective measurements in the $\sigma_x^{\otimes 4}$ basis, consisting of a HWP set to $22.5^\circ$ followed by a PBS. The measured outcomes correspond to the average probabilities given in Eq.~(\ref{eq:pro}) for the $N=4$ and $D=0$ case.

Figure~\ref{fig:figure3} summarizes the sensitivity bounds $\Delta^2 \phi$ of the probe states under varying levels of dephasing noise. Figure~\ref{fig:figure3} shows the experimentally obtained sensitivities of the GHZ state (orange symbols) and the optimal protocol (purple symbols), together with the corresponding QCRBs (solid lines) and CRBs (dashed lines). For comparison, the QCRB for mode- and particle-separable (MsPs) states~\cite{gessner2018} is shown as a cyan solid line. Detailed calculation of the QCRB for MsPs states is provided in Supplementary Material Sec.~\rom{1}--C~\cite{Supple}. The CRBs are evaluated using the experimentally measured GHZ-state parameters obtained in the absence of induced dephasing ($D=0$).

For the four-photon GHZ state measured in the $\sigma_x^{\otimes 4}$ basis with eigenstates $|\pm 1\rangle$, we obtain visibilities of $V^{+}_{\mathrm{GHZ}} = 0.745 \pm 0.013$ and $V^{-}_{\mathrm{GHZ}} = 0.725 \pm 0.015$, as defined in Eq.~(\ref{eq:pro}). These values are extracted by scanning $\phi_1 \in [0, \pi/2]$ while fixing $\phi_2 \simeq \phi_3 \simeq \phi_4 \simeq 0$. In the absence of dephasing noise, the measured sensitivity of the GHZ state is $\Delta^2 \phi_{\mathrm{GHZ}} = 0.109 \pm 0.004$, corresponding to a $3.60 \pm 0.15$~dB improvement over the SQL, and a $2.42 \pm 0.15$~dB reduction relative to the HS.

To investigate the impact of decoherence, we apply identical dephasing noise to all nodes, such that $D_1 = D_2 = D_3 = D_4$, and measure the sensitivities of both the GHZ and probe state with the optimal protocol. For quartz plate lengths of $\{4, 6, 8, 10\}$~mm, corresponding to dephasing strengths of $\{0.120, 0.252, 0.384, 0.528\}$, we obtain $\Delta^2 \phi_{\mathrm{GHZ}} = \{0.187 \pm 0.009,\, 0.350 \pm 0.012,\, 0.886 \pm 0.105,\, 2.28 \pm 0.55\}$ and $\Delta^2 \phi_{\mathrm{opt}} = \{0.125 \pm 0.005,\, 0.145 \pm 0.008,\, 0.150 \pm 0.006,\, 0.168 \pm 0.011\}$. These values are shown as orange and purple dots in Fig.~\ref{fig:figure3}, respectively. The procedure used to calibrate the dephasing strength from the quartz plate length is described in Supplementary Material Sec.~\rom{2}--B~\cite{Supple}.

Notably, while the GHZ state rapidly loses its quantum advantage for dephasing strengths $D \gtrsim 0.187$, the optimal protocol maintains quantum-enhanced sensitivity across all tested noise levels. The observed enhancement ranges from $1.72 \pm 0.29$~dB to $3.01 \pm 0.17$~dB relative to the SQL, demonstrating the robustness of the proposed distributed quantum sensing protocol against decoherence.

Figure~\ref{fig:figure4} presents the experimental estimation of the sensitivity achieved with the optimal protocol, $\Delta \phi_{\mathrm{opt}}$. Figures~\ref{fig:figure4}(a), (b), and (c) show the results obtained under strong dephasing conditions, corresponding to dephasing strengths of 0.252, 0.384, and 0.528, respectively, for which the conventional GHZ state no longer exhibits quantum-enhanced sensitivity. The upper panels display the average outcome probabilities $P^{\pm}_{\mathrm{opt}}$ of the optimal protocol, measured by scanning $\phi_1$ while fixing the remaining phase shifts at $\phi_2 \simeq \phi_3 \simeq \phi_4 \simeq \{\pi/9, 0, 0\}$. The probabilities are extracted from fourfold coincidence counts with an average sample number $\bar{\mu} \simeq 643$, collected over an integration time of 750~s per data point.

The lower panels show the estimated standard deviation $\Delta \phi_{\mathrm{est}}$ of the phase estimator $\phi_{\mathrm{est}}$ obtained using the optimal protocol. The data are plotted together with the corresponding CRBs, calculated from the experimentally measured probabilities $P^{\pm}_{\mathrm{opt}}$, as well as the SQL and HS, given by $1/(\sqrt{\mu N})$ and $1/(\sqrt{\mu}N)$, respectively. Further details of estimation is provided in End Matter. The experimentally obtained $\Delta \phi_{\mathrm{est}}$ shows good agreement with the CRB for the optimal protocol. Small deviations observed for a few data points arise primarily from phase instabilities due to the finite number of estimation samples.

Importantly, the sensitivity achieved with the optimal protocol remains below the SQL even under strong dephasing, up to $D \simeq 0.528$, in stark contrast to the GHZ state, whose quantum advantage is rapidly lost. These results demonstrate that while the sensitivity of conventional GHZ-based sensing degrades sharply with increasing decoherence, our protocol sustains quantum-enhanced phase estimation in highly noisy environments. Moreover, the achievable sensitivity can be further improved at higher dephasing strengths by employing entangled states with increased visibility. Experimental results illustrating this regime, obtained using locally distributed GHZ and the optimal protocol without the 7~km fiber spools, are provided in Supplementary Material Sec.~\rom{2}--C~\cite{Supple}.

In summary, we have proposed and experimentally demonstrated a noise-robust DQS protocol that sustains quantum-enhanced sensitivity across all levels of dephasing. Our theoretical analysis shows that the sensitivity bound can be preserved by a simple strategy based on applying local unitary operations to each node of a GHZ state before and after the dephasing process. While the sensitivity of a conventional GHZ state rapidly loses its quantum advantage, exhibiting a $9.60 \pm 0.94$~dB reduction relative to the SQL under strong dephasing ($D \simeq 0.528$), the optimal protocol achieves a $1.72 \pm 0.29$~dB enhancement over the SQL for the $N=4$, $d=4$ case.

Although quantum-enhanced sensitivity can in principle be preserved under severe decoherence by improving the visibility of entangled states through techniques such as entanglement purification, these approaches typically require additional entangled resources and post-selection~\cite{chen2017,pan2003}. In contrast, our protocol relies solely on local unitary operations applied to an existing distributed GHZ state, without the need for ancillary entanglement or probabilistic filtering, and is therefore naturally scalable to higher-dimensional systems. Notably, while the sensitivity of GHZ-based DQS rapidly degrades below the SQL as the system dimension increases, our approach efficiently sustains quantum-enhanced sensitivity even in high-dimensional scenarios.

These features make the proposed protocol well suited for deployment in existing fiber-based quantum network architectures, which inevitably suffer from dephasing noise~\cite{wengerowsky2018,wengerowsky2020,neumann2022}. The present protocol is designed for independent local dephasing with a pre-defined noise basis and does not generally protect against arbitrary stochastic rotations with an unknown noise axis. Moreover, integrating our approach with decoherence-free subspaces~\cite{bate2025, hamann2022} to handle spatially-correlated noise, alongside quantum repeaters~\cite{xia2019, azuma2023} and quantum memories~\cite{bhaskar2020}, could provide a comprehensive solution for mitigating generalized noise over long-distance quantum networks. Furthermore, the underlying principle of local unitary protection against decoherence is not restricted to photonic platforms and can be extended to other quantum sensing architectures, including cold atoms~\cite{greve2022} and trapped ions~\cite{gilmore2021}. Our results thus provide a practical and scalable framework for realizing real-world distributed quantum sensor networks.

\vspace{1em}
\textit{Data availability}---The data that support the findings of this study are available from the corresponding author upon request.

\vspace{1em}
\textit{Acknowledgements}---This work was partly supported by National Research Foundation of Korea (NRF) grant funded by the Korea government (MSIT) (RS-2022-NR068817, RS-2023-NR119925, RS-2024-00336079), Institute for Information \& communications Technology Planning\&Evaluation (IITP) grant funded by the Korea government (MSIT) (RS-2023-00222863, RS-2025-02292999), the National Research Council of Science and Technology (NST) by the Korea government (MSIT) (GTL25011-000), National Information Society Agency (NIA) funded by the Korea government (MSIT) [Quantum technology test verification and consulting support in 2026], and the KIST research program (26E0001, 26E0011, 26V0530).


\begin{widetext}
\begin{center}
\textbf{\large End Matter}
\end{center}
\end{widetext}



{\it Quantum and classical Fisher information matrices}---We theoretically evaluate the sensitivity bounds using the QCRB and the CRB. After passing through the dephasing channels, the quantum probe states evolve into mixed states $\mathcal{E}(\rho)$, which can be decomposed as $\mathcal{E}(\rho) = \sum_i \lambda_i |\lambda_i\rangle\langle\lambda_i|$.

The QCRB is determined by the QFIM, whose elements are given by~\cite{liu2019}
\begin{equation}
	\begin{split}
		F_{kl} =
		&\sum_i \frac{(\partial_k \lambda_i)(\partial_l \lambda_i)}{\lambda_i}
		+ \sum_i 4 \lambda_i \, \mathrm{Re}\!\left( \langle \partial_k \lambda_i | \partial_l \lambda_i \rangle \right) \\
		&- \sum_{i,j} \frac{8 \lambda_i \lambda_j}{\lambda_i + \lambda_j}
		\, \mathrm{Re}\!\left(
		\langle \partial_k \lambda_i | \lambda_j \rangle
		\langle \lambda_j | \partial_l \lambda_i \rangle
		\right),
		\label{eq:QFIM}
	\end{split}
\end{equation}
where $\lambda_i$ and $|\lambda_i\rangle$ denote the eigenvalues and eigenvectors of the mixed state, and $\partial_k \equiv \partial / \partial \phi_k$.

For practical estimation strategies based on specific measurements, the CRB is evaluated using the CFIM, defined as
\begin{equation}
	F_{\mathrm{C}(k,l)} =
	\sum_{m} \frac{1}{P_m}
	\left( \frac{\partial P_m}{\partial \phi_k} \right)
	\left( \frac{\partial P_m}{\partial \phi_l} \right),
	\label{eq:FIM}
\end{equation}
where $P_m$ denotes the probability of obtaining the $m$th measurement outcome.

When the QFIM or CFIM is non-invertible, we employ the Moore--Penrose pseudoinverse, denoted by $\bold{F}^{+}_{\mathrm{Q}}$ and $\bold{F}^{+}_{\mathrm{C}}$, respectively~\cite{namkung20243}. Detailed calculations of the QCRB and CRB for the GHZ and probe states with the optimal protocol are provided in the Supplementary Material Sec.~\rom{1}.
\\

{\it Experimental setup}---The four-photon GHZ state was generated using a mode-locked Ti:sapphire laser (Coherent Chameleon Ultra~II) operating at a central wavelength of 780~nm, with a pulse duration of 150~fs, a repetition rate of 80~MHz, and an average pump power of 2~W. The pump beam was split into two spatial paths, and in each path the polarization was prepared in the diagonal state $|D\rangle = (|H\rangle + |V\rangle)/\sqrt{2}$. Each beam was then directed into a Sagnac interferometer to generate polarization-entangled Bell states, $|\psi\rangle = (|HH\rangle + |VV\rangle)/\sqrt{2}$,
via type-II SPDC.

The SPDC process was implemented using a 2-mm-thick periodically poled KTiOPO$_4$ (PPKTP) crystal with a poling period of $\Lambda = 46.175~\upmu\mathrm{m}$ (Raicol). Here, $|H\rangle$ and $|V\rangle$ denote horizontal and vertical polarization states, respectively. One photon from each Bell pair was directed to a polarizing beam splitter (PBS), where the photons were combined to form the four-photon GHZ state. The optical path lengths were carefully adjusted to ensure the simultaneous arrival of the photons at the PBS. At the PBS, horizontally (vertically) polarized components are transmitted (reflected), resulting in the coherent superposition at the output mode.

To suppress frequency correlations between photons from independent pairs and to enhance photon indistinguishability, the down-converted photons were spectrally filtered using bandpass filters with a full width at half maximum of 12~nm. Further details regarding the characterization of frequency correlations are provided in Supplementary Material Sec.~\rom{2}--A.

In our experimental implementation, we obtained a two-photon count rate of 17 kHz in each Sagnac interferometer, with a photon-pair generation probability of $p \sim 2.36\times10^{-3}$ and a total transmission efficiency of $\eta \sim 0.30$. Using the generalized count rate relation for a 2$N$-photon GHZ state $p_{2N}=fp^{N}\left(\frac{1}{2}\right)^{N-1}\eta^{2N}$~\cite{jin2014}, the expected four-photon count rate is approximately 1.8 Hz, which is in good agreement with the experimentally obtained four-photon GHZ state count rate of 1.5 Hz reported in Supplemental Material II-C. Higher multiphoton count rates can be achieved by improving the source brightness and overall collection, transmission, and detection efficiencies, facilitating the generation of larger multipartite GHZ states~\cite{wang2016}.
\\

{\it Estimation of the standard deviation}---The standard deviation of the estimated phase, $\Delta \phi_{\mathrm{est}}$, was evaluated using a standard bootstrapping procedure based on repeated measurements performed at fixed phase settings~\cite{slussarenko2017}. At each phase value, approximately 640 measurement samples were collected, and the measurement process was repeated five times to generate independent data sets.

From these data, 100 bootstrap samples were generated by randomly resampling from the five measurement sets. For each bootstrap sample, the estimated phase $\phi_{\mathrm{est}}$ and its standard deviation $\Delta \phi_{\mathrm{est}}$ were obtained using the MLE, as shown in Fig.~\ref{fig:figure4}. The error bars for $\Delta \phi_{\mathrm{est}}$ were then calculated as $\delta(\Delta \phi) = \Delta \phi / \sqrt{2(m - 1)}$, where $m = 100$ denotes the number of bootstrap samples~\cite{liu2021,zhao2021}.
\end{document}